\documentclass[longbibliography,twocolumn,prl,aps,superscriptaddress,showpacs,amsmath,amssymb,floatfix]{revtex4-2}
\usepackage{bm}
\usepackage{xcolor}
\usepackage{amsfonts}
\usepackage{amsmath}
\usepackage{amssymb}
\usepackage{graphicx}
\usepackage{tabularx}
\usepackage{multirow}
\usepackage{braket}
\usepackage{commath}%
\usepackage{comment}
\usepackage[colorlinks=true, letterpaper=true, pdfstartview=FitV,  linkcolor=blue, citecolor=blue, urlcolor=blue]{hyperref}



\begin{document}
\title{Phonon Drag Nonlinear Anomalous Nernst Effect}

\author{Weijian Li}
\affiliation{Institute of Applied Physics and Materials Engineering, University of Macau, Macau, China}

\author{Jin Cao}
\affiliation{Research Laboratory for Quantum Materials, Department of Physics and Materials, The Hong Kong Polytechnic University, Hong Kong, China}

\author{Xue-Jin Zhang}
\affiliation{Institute of Applied Physics and Materials Engineering, University of Macau, Macau, China}

\author{Xukun Feng}
\affiliation{State Key Laboratory of Surface Physics and Interdisciplinary Center for Theoretical Physics and Information Sciences, Fudan University, Shanghai 200433, China}

\author{Shen Lai}
\email{laishen@um.edu.mo}
\affiliation{Institute of Applied Physics and Materials Engineering, University of Macau, Macau, China}

\author{Cong Xiao}
\email{congxiao@fudan.edu.cn}
\affiliation{State Key Laboratory of Surface Physics and Interdisciplinary Center for Theoretical Physics and Information Sciences, Fudan University, Shanghai 200433, China}

\author{Shengyuan A. Yang}
\email{shengyuan.yang@polyu.edu.hk}
\affiliation{Research Laboratory for Quantum Materials, Department of Physics and Materials, The Hong Kong Polytechnic University, Hong Kong, China}

\begin{abstract}
While phonon drag has been extensively studied in Seebeck effect, its role in spontaneous transverse thermoelectricity, i.e., anomalous Nernst effect, remains unexplored. Here, we propose a phonon-drag nonlinear anomalous Nernst effect (NANE) in inversion-breaking nonmagnetic materials. It originates from the concerted action of phonon drag and electronic Berry curvature. This mechanism is unique to the Nernst response, in the sense that it has no counterpart in the nonlinear Hall response, thereby offering a case that violates the nonlinear Mott relation. We formulate this effect in terms of a phonon-drag Berry curvature dipole, which characterizes the coupled electron-phonon system. Through model study and first-principles calculations on bilayer WTe$_2$, we demonstrate that the phonon drag contribution can dominate the NANE at low temperatures, producing a characteristic peak feature in its temperature dependence.
Factors that can further enhance this effect are analyzed.
These findings unveil the significance of phonon drag in nonlinear transport phenomena and establish a new mechanism for nonlinear thermoelectricity.
\end{abstract}

\maketitle

Anomalous Nernst effect — the generation of a transverse electric current $j_y$ by a longitudinal temperature gradient $\partial_x T$ in the absence of external magnetic field — has attracted great interest~\cite{lee2004,xiao2006,Miyasato2007,Qin2011,Behnia2017ANE,ikhlas2017large,Guin2019CoSnSNernst,sakai2020iron,Xiao2020unified,pan2022giant,Guo2023Onsager,hu2026fermiology}. In the linear response regime, this effect requires the system to have magnetic ordering.
In recent few years, the nonlinear anomalous Nernst effect (NANE), with $j_y\propto (\partial_x T)^2$, has been proposed~\cite{yu2019,zeng2019} and experimentally studied~\cite{liu2025abagraphene,nakagawa2026observation}, which opened a new frontier of
thermoelectricity. Unlike its linear counterpart, NANE can be realized in nonmagnetic systems, significantly broadening the possible material platforms. Its inherent rectifying character also makes NANE promising for waste-heat recovery, thermoelectric generator, and sensor applications.

The theoretical development of NANE parallels that of nonlinear anomalous Hall effect (which is driven by $E$ field) ~\cite{sodemann2015,ma2019,kang2019nonlinear,du2019,xiao2019scaling,Isobe2020,He2022graphene,Duan2022PRL,gao2014,wang2021,liu2021second,Gao2023QM}. Indeed, to date, the identified mechanisms for NANE, such as from Berry-curvature dipole~\cite{zeng2019,yu2019}, Berry-connection polarizability~\cite{gao2018,Yu2025NVNE,zhang2025intrinsic,Yu2026NANE}, and skew scattering~\cite{Zhang2026leading,liu2025abagraphene,nakagawa2026observation}, are all direct extensions from those for nonlinear Hall response.
And this correspondence was quantitatively manifested in a nonlinear Mott relation, connecting their respective response coefficients for several mechanisms~\cite{Zeng2020relation,wang2022quantumtheory,zhang2025intrinsic,liu2025abagraphene,Zhang2026leading,yang2026nonlinear}. Hence, one may naturally wonder: \emph{Is there any mechanism that is special for NANE,} i.e., works for NANE but \emph{not} for nonlinear anomalous Hall effect?

On the other hand, phonon drag — the process of momentum transfer from nonequilibrium phonons to electrons, which
``drags'' electrons to move along the phonon flow — is a well-established notion~\cite{gurevich1945thermoelectric,herring1954thermoelectric,gurevich1989,ziman2001electrons,behnia2015fundamentals}. It has been extensively studied in
longitudinal thermoelectric transport, i.e., Seebeck effect, where it can make a significant contribution to thermal power in many materials at low temperatures~\cite{gurevich1945thermoelectric,herring1954thermoelectric,gurevich1989,ziman2001electrons,behnia2015fundamentals,zhou2015abinitio,yalamarthy2019,kimura2021,xu2021,Matsuura2026dragreview}. A few recent works also recognized its importance in transverse (linear) thermoelectric responses under external magnetic field~\cite{xu2021,jiang2022,endo2024,xiang2026}. Then, a natural question is: \emph{Does phonon drag play any important role in nonlinear thermoelectric transport?}

\begin{figure}[pt]
\centering
\includegraphics[width=0.95\columnwidth]{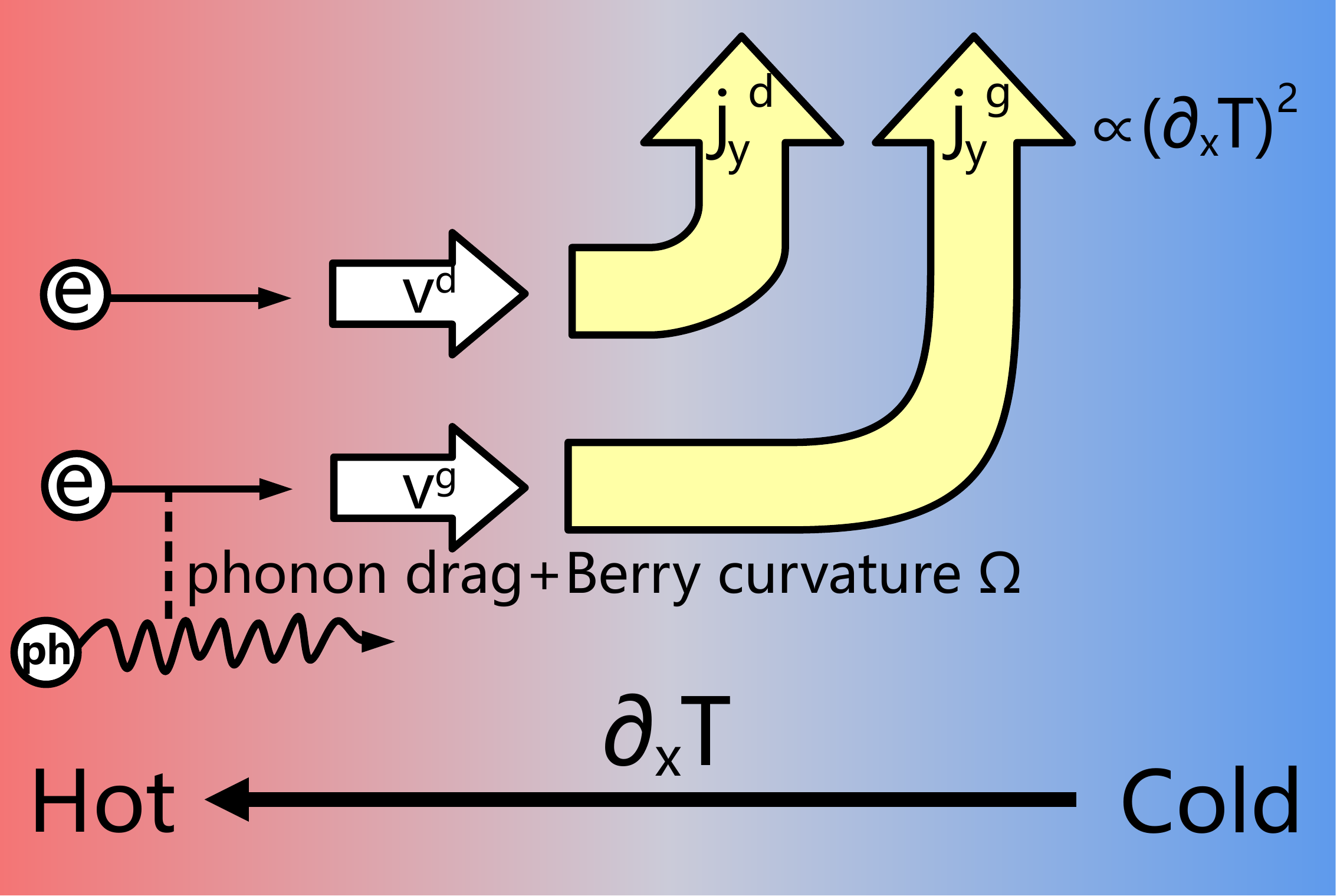}
\caption{Schematics of phonon-drag NANE.
Apart from driving electron diffusion, a temperature gradient $\bm\nabla T$ also drives phonons out of equilibrium.
These off-equilibrium phonons produce a drag on the electron motion, which can be captured by a phonon-drag velocity $v^\text{g}$ of electrons. Combined with Berry curvature $\bm\Omega$, this leads to a phonon-drag NANE with a nonlinear Nernst electric current $\propto (\nabla T)^2$, which can dominate the Nernst response at low temperatures.
}
\label{schematic}
\end{figure}

In this work, we address the above questions by revealing a new mechanism for NANE from the combined action of
phonon drag and electron Berry curvature. We show that in an electron-phonon coupled system, a temperature gradient not only couples to Berry curvature, but also induces a phonon-drag velocity for electrons, whose concerted action leads to a NANE current (Fig.~\ref{schematic}).
Notably, this mechanism has no correspondence in nonlinear anomalous Hall effect, thereby it offers an example that violates the nonlinear Mott relation.
Its response coefficient is characterized by a new geometric quantity, the phonon-drag Berry curvature dipole (PD-BCD), which describes the coupled  electron-phonon system, differing from the familiar purely electronic Berry curvature dipole (eBCD). This mechanism can lead to a pronounced peak of NANE at low temperatures, which dominates over the previous studied eBCD mechanism by orders of magnitude. We elucidate the factors that can further enhance this response. The significance and the key features of phonon-drag NANE are demonstrated in a Dirac model and in a concrete material example, bilayer T$_d$-WTe$_2$, by using first-principles calculations. These findings unveil the importance of phonon drag in nonlinear transport effects and open a new route for low-temperature thermoelectric applications.


\emph{\color{blue}Phonon-drag velocity.}
We first review the description of phonon drag and show that its influence on electron dynamics can be
captured by a ``phonon-drag velocity'' $\bm v^\text{g}$ for electrons at Fermi surface.

Under applied temperature gradient $\bm \nabla T$, the phonons are driven out of equilibrium. This is commonly described by the phonon kinetic equation:
\begin{eqnarray}\label{11}
  \boldsymbol{c}_{\lambda}\cdot\bm \nabla T\frac{\partial N^0_{\lambda}}{\partial T} = -\frac{\delta N_{\lambda}}{\tau_\text{p}},
\end{eqnarray}
where $\lambda\equiv (\sigma \bm q)$ is a collective label for phonon modes, $\sigma$ and $\bm q$ are respectively the phonon branch index and momentum, $\bm c_\lambda$ is the phonon velocity,
$N^0_{\lambda}$ is the equilibrium Bose-Einstein distribution, $\delta N_\lambda$ is the off-equilibrium part,
and $\tau_{\text{p}}$ is the phonon relaxation time, which in general also depends on $\lambda$.

The off-equilibrium phonons, described by $\delta N$, lead to a phonon flow from hot to cold regions. Meanwhile, via electron-phonon interaction, they also drag electrons to move along with them.

The response of electrons is described by the electron kinetic equation:
\begin{eqnarray}\label{kinetic}
  \frac{df_\ell}{dt}=\mathcal{I}_c\left[f_\ell\right],
\end{eqnarray}
where $\ell\equiv (n\bm k)$ labels the electronic states, with $n$ and $\bm k$ being the electron band index and momentum,
$f_\ell$ is the electronic distribution function, and
\begin{eqnarray}
    \mathcal{I}_c\left[f_\ell\right]=-\sum_{\ell^\prime}\left[w_{\ell^\prime \ell}f_{\ell}\left(1-f_{\ell^\prime}\right)-(\ell\leftrightarrow \ell^\prime)\right] \label{collision}
\end{eqnarray}
is the collision integral, with
$w_{\ell^\prime\ell}$ being the scattering rate from state $\ell$ to $\ell^\prime$. The influence of off-equilibrium phonon on electron dynamics, i.e., phonon drag, enters Eq.~(\ref{kinetic}) via the collision integral $\mathcal{I}_c$.

Generally, scattering of electrons can come from static disorders, such as impurities and defects, and dynamic disorders, such as phonons.
At low temperatures, the static disorder scattering usually dominates $w_{\ell^\prime\ell}$. However, scattering from off-equilibrium phonons provides a qualitatively distinct contribution, as it enables a net momentum transfer from phonons to electrons.
Its corresponding scattering rate can be expressed as~\cite{ziman2001electrons}
%
\begin{eqnarray}
w^\text{drag}_{\ell'\ell}=w^\text{drag}_{\ell\ell^\prime}=\frac{2\pi}{\hbar}\sum_{\lambda}\delta N_{\lambda}\Gamma^\text{ep}_\lambda, \label{scattering rate}
\end{eqnarray}
where
$\Gamma^\text{ep}_\lambda=|g_{\ell'\ell,\lambda}|^2\delta(\varepsilon_{\ell^\prime}-\varepsilon_{\ell}-\hbar\omega_{\lambda})\delta_{\bm{k}',\bm{k +\bm{q}}}+ (\ell\leftrightarrow \ell^\prime)$
is the scattering kernel, with the two terms corresponding to absorption and emission of a phonon, $\varepsilon_\ell$ is the electron energy, $\omega_{\lambda}$ is the phonon frequency, and $g_{\ell'\ell,\lambda}$ is the electron-phonon coupling strength.


To leading order in temperature gradient, $\delta N\propto \nabla T$ from Eq.~(\ref{11}). This indicates that $w^\text{drag}\propto \nabla T$ hence
can be regarded as an \emph{effective driving} term in the electron kinetic equation. This point can be seen more precisely, by separating the $w^\text{drag}$ contribution from the collision integral and moving it to the left side of Eq.~(\ref{kinetic}). The result is
%
%
\begin{eqnarray}\label{55}
    \bm{v}_\ell\cdot\bm\nabla T\frac{\partial f_\ell^0}{\partial T} + \bm U_\ell^\text{g}\cdot\frac{\bm\nabla T}{T}= -\frac{\delta f_\ell}{\tau_\text{e}}.
\end{eqnarray}
Here,  $f^0_\ell$ and $\delta f_\ell$ are the equilibrium and off-equilibrium part of electron distribution
(for phonon-drag NANE, we only need the part of $\delta f_\ell$ linear in $\nabla T$, as shown below), $\tau_\text{e}$
is the electron relaxation time due to other scattering sources (including equilibrium phonons);
the first term on the left side is the direct driving on electrons by temperature gradient, $\bm v_\ell$ is the electron velocity; and the second term captures the effective driving from phonon drag, with
%
%
\begin{eqnarray}\label{U}
\boldsymbol{U}^{\text{g}}_{\ell}=\sum_{\ell',\lambda}\frac{2\pi \omega_{\lambda}\tau_\text{p}}{k_BT}\Gamma^\text{ep}_\lambda N^0_{\lambda}(N^0_{\lambda}+1)(f^0_{\ell'}-f^0_{\ell})\boldsymbol{c}_{\lambda}
\end{eqnarray}
having the dimension of velocity.

The factor $(f^0_{\ell'}-f^0_{\ell})$ in Eq.~(\ref{U}) indicates $\boldsymbol{U}^{\text{g}}_{\ell}$ is strongly concentrated on Fermi surface. To manifest this Fermi-surface character, we write
$\bm U^\text{g}_\ell=k_BT(-f_0')\bm v^{\text{g}}_\ell$, where $f'_0 \equiv \partial_{\varepsilon_\ell} f^0_\ell$, and
\begin{eqnarray}
    \bm v^\text{g}_\ell=-\sum_{\ell^\prime,\lambda}\frac{2\pi \omega_{\lambda}\tau_\mathrm{p}}{k_BT}\Gamma^\text{ep}_\lambda
    \left[N^0(\varepsilon_{\ell^\prime}-\varepsilon_\ell)+f^0(\varepsilon_{\ell^\prime})\right]\bm{c}_{\lambda}
\end{eqnarray}
is referred to as the phonon-drag velocity of electrons.

Now, solving the electron distribution from Eq.~(\ref{55}), $\delta f_\ell$ comprises two contributions, corresponding to the
two driving terms in Eq.~(\ref{55}):
\begin{eqnarray}
    \delta f_\ell=\delta^\text{d} f_\ell+\delta^\text{g} f_\ell, \label{distribution}
\end{eqnarray}
where $\delta^\text{d} f_\ell=-\tau_\text{e}\partial_T f_\ell^0 (\bm{v}_\ell\cdot\bm \nabla T)$ is the usual diffusive contribution, and
\begin{gather}
    \delta^\text{g} f_{\ell} = \tau_\text{e}k_B f'_0 (\bm{v}_\ell^\text{g}\cdot \bm{\nabla} T)
\end{gather}
is the additional contribution due to phonon drag.

\emph{\color{blue}Phonon-drag NANE.}
Consider a nonmagnetic system. As shown in previous studies~\cite{yu2019,zeng2019,Varshney2025inlne}, the presence of electronic Berry curvature $\bm\Omega_\ell$
and off-equilibrium distribution $\delta f\propto \nabla T$ leads to a NANE current, which can be formulated as
%
%
%
\begin{eqnarray}\label{ANE}
    \bm j = -\frac{\bm \nabla T}{T} \times \frac{e}{\hbar}\int [d\bm k]\left(\varepsilon_{n\bm{k}}-\mu\right)\bm \Omega_{n\bm{k}} \delta f_{n\bm{k}},
\end{eqnarray}
where $[d\bm k]\equiv \sum_n d\bm{k}/(2\pi)^D$ is a shorthand notation, $D$ is the system's dimension, and $(-e)$ is the electron charge.

Inserting the result Eq.~(\ref{distribution}) into Eq.~(\ref{ANE}) yields two contributions to NANE:
\begin{align}
    j_a=  \epsilon_{abd}\left(  \alpha^\text{d}_{dc}+\alpha^\text{g}_{dc} \right)\partial_b T\, \partial_c T,
\end{align}
where the roman subscripts label the Cartesian components, and $\epsilon$ is the Levi-Civita symbol.
The response coefficient (we suppress the $n\bm k$ labels of quantities)
\begin{eqnarray}\label{eq:BCD}
    \alpha^{\text{d}}_{ab} =-\frac{ek_B^2 \tau_\text{e}}{\hbar}\int[d\bm k]\Big(\frac{\varepsilon-\mu}{k_BT}\Big)^2 \Omega_a v_b f'_0
\end{eqnarray}
is the diffusive NANE due to eBCD (i.e., a weighted integral of $\Omega_a v_b$ on Fermi surface), which has been a focus of previous studies. And the other contribution
\begin{eqnarray}\label{eq:alpha_drag}
    \alpha^{\text{g}}_{ab} =-\frac{e k_B^2\tau_\text{e}}{\hbar }\int [d\bm k]\Big(\frac{\varepsilon-\mu}{k_B T}\Big)\Omega_a v^{\text{g}}_b f'_0
\end{eqnarray}
is our proposed new NANE from the concerted action of Berry curvature and phonon drag. Formula (\ref{eq:alpha_drag}) is a main result of this work.

We have a few remarks. (i) From Eq.~(\ref{eq:alpha_drag}), one observes that phonon-drag NANE is a Fermi surface property. (ii) The integral in Eq.~(\ref{eq:alpha_drag}) resembles a Berry curvature dipole, with the electron velocity replaced by the phonon-drag velocity
($v \mapsto v^{\text{g}}$), hence we refer to it as the PD-BCD. Note that PD-BCD is fundamentally different from eBCD.
eBCD is a property only of the electron system. In comparison, PD-BCD describes the composite system of electrons and phonons: It involves not only the electronic Berry curvature, but also information of phonon system and electron-phonon coupling, captured by $v^\text{g}$. (iii) Considering the transformation under time-reversal operation $\mathcal T$, both the Berry curvature and the phonon-drag velocity are odd functions in momentum space, so $\Omega v^{\text{g}}$ is even. Therefore, the phonon-drag NANE is a $\mathcal T$-even response, allowed in nonmagnetic systems.


Below, we make a comparison between phonon-drag NANE $\alpha^{\text{g}}$ and eBCD NANE $\alpha^{\text{d}}$.
Let us first have an estimation of the magnitude of phonon-drag velocity. Assuming phonon drag is dominated by acoustic (linearly dispersing) phonons, which is usually the case in the temperature range where phonon drag is important, we obtain the following estimation of $v^\text{g}$~\cite{supp}:
\begin{eqnarray}
    v^{\text{g}}\sim c_\text{p} \frac{\tau_\text{p}}{\tau_\text{ep}} \frac{\hbar c_\text{p} k_F}{k_BT}, \label{key}
\end{eqnarray}
where $\tau_\text{ep}$ is the electron transport relaxation time due to electron-phonon scattering, and $k_F$ is the electronic Fermi wave vector. Then, applying Sommerfeld expansion to Eqs.~(\ref{eq:BCD}) and (\ref{eq:alpha_drag}), the ratio ${\alpha^\text{g}}/{\alpha^\text{d}}$ can be roughly estimated as
\begin{eqnarray}\label{RR}
  {\alpha^\text{g}}/{\alpha^\text{d}}\sim
    \frac{v^\text{g}}{v_F} \frac{k_B T}{\varepsilon_F} \sim \Big(\frac{c_\text{p}}{v_F}\Big)^2 \frac{\tau_\text{p}}{\tau_\text{ep}},
\end{eqnarray}
where $v_F$ is electron's Fermi velocity.

We make the following observations. First, since typically $\tau_\text{ep}\propto v_F$~\cite{ziman2001electrons}, the ratio has a $v_F^{-3}$ dependence. This means the dominance of phonon-drag NANE is favored by small $v_F$, i.e., for electronic bands with flatter dispersion at Fermi level.

Second, regarding the dependence on $c_\text{p}$, it is known that $\tau_\text{ep}\propto c_\text{p}^m$ with $m>4$ at low temperatures~\cite{ziman2001electrons}, so ${\alpha^\text{g}}/{\alpha^\text{d}}$ would become larger for smaller phonon velocity.

Third, in Eq.~(\ref{RR}), although the factor $(c_\text{p}/v_F)^2$ is typically much less than $1$, the $({\tau_\text{p}}/{\tau_\text{ep}})$ factor can in principle achieve a large value.
In fact, $({\tau_\text{p}}/{\tau_\text{ep}})$ strongly depends on temperature $T$, and is the main source of $T$-dependence of $\alpha^\text{g}$. We may write
$
  \alpha^\text{g}(T)\propto \tau_\text{p}(T)/\tau_\text{ep}(T).
$
(In comparison, the $T$-dependence of $\alpha^\text{d}$ is much weaker.) For $T$ much below the Debye temperature, the phonon relaxation is dominated by boundary scattering~\cite{casimir1938,callaway2013quantum}, so $\tau_\text{p}$ becomes independent of $T$. Meanwhile, with decreasing $T$, the rate $1/\tau_\text{ep}(T)$ tends to vanish, since the phonon population diminishes. More specifically, down to the Bloch-Grüneisen regime, one has $1/\tau_\text{ep}\propto T^n$ with $n>3$~\cite{ziman2001electrons,das2011electronic}. Hence, $\alpha^\text{g}(T)\propto T^n$ at very low temperatures. On the other hand, at elevated temperatures, when phonon-phonon scattering becomes important, it will result in a rapid decrease of $\tau_\text{p}$ with $T$~\cite{herring1954phonons,callaway1959}. Physically, the phonon's momentum will be more efficiently relaxed via
(Umklapp) phonon-phonon scattering instead of transferring to electrons. Hence, $\alpha^\text{g}$ should decrease with $T$ in this regime. This analysis shows that as a function of $T$, $\alpha^\text{g}$ should generally exhibit a non-monotonic variation and is expected to have a peak feature at some intermediate $T$ between the two regimes. This behavior is analogous to the phonon-drag contribution in longitudinal (linear) thermopower, where a phonon-drag peak can be observed in experiment~\cite{Matsuura2026dragreview} (typically in the range from a few Kelvin to a hundred K or even higher).

To have an assessment of ${\alpha^\text{g}}/{\alpha^\text{d}}$, let us take bulk T$_d$-WTe$_2$ as an example. It has $v_F \sim 10^5\,\text{m/s}$~\cite{soluyanov2015type,li2017evidence} and $c_\text{p} \sim  5 \times 10^3\,\text{m/s}$~\cite{liu2016,wu2020}. From transport measurements, ultrafast pump--probe experiments, and first-principles calculations, $\tau_\text{ep} \sim 10^{-12}\,\text{s}$ is found at low temperatures $\sim 10\,\text{K}$~\cite{dai2015,vool2021imaging}. At this temperature, $\tau_\text{p}$ is dominated by boundary scattering. For a sample size $L \sim 10\,\mu\text{m}$, $\tau_{\text{p}} \sim \tau_{\text{B}} \sim {L}/{c_\text{p}} \sim 2\times 10^{-9}\,\text{s}$ ($\tau_\text{B}$ is the boundary scattering time).
Inserting these numbers into Eq.~(\ref{RR}), we find
$\alpha^\text{g}/\alpha^\text{d} \sim 5$. This indicates that phonon-drag NANE can dominate the response.

\begin{figure}[pt]
    \centering
    \includegraphics[width=1.0\linewidth]{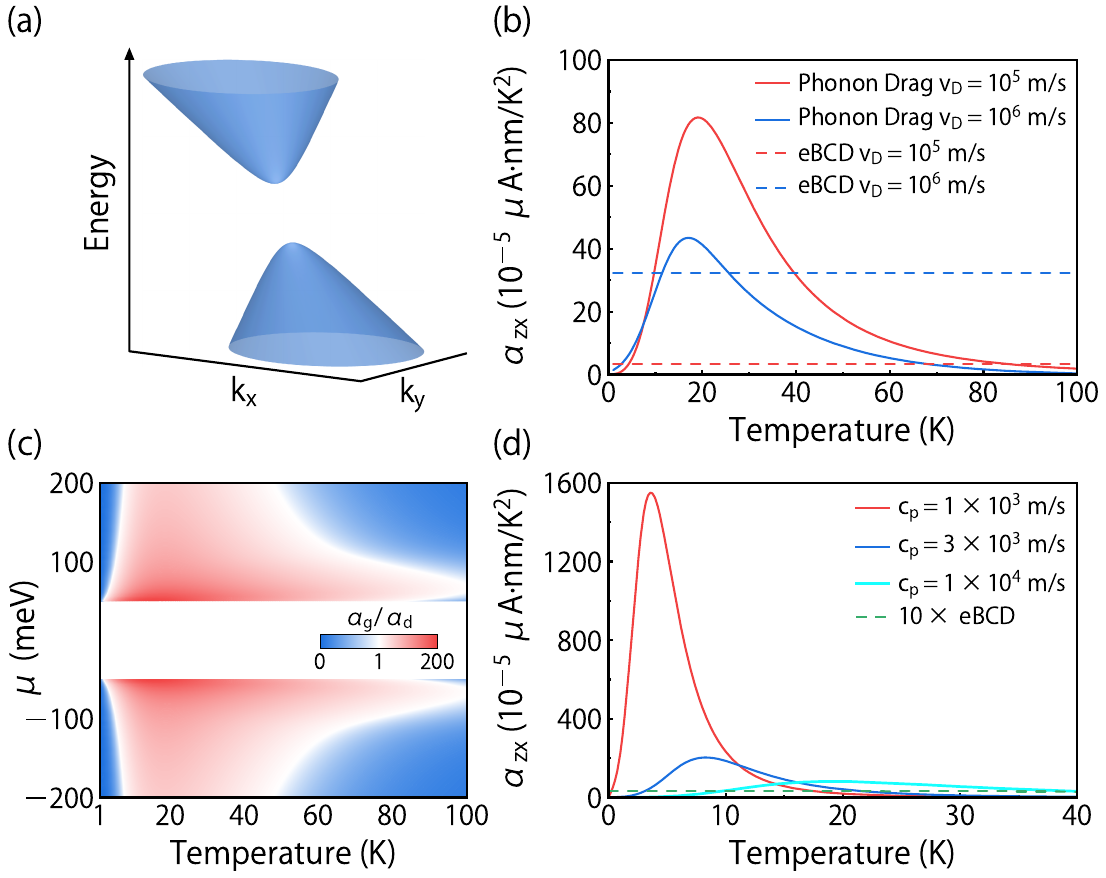}
    \caption{(a) Band structure of the Dirac model (\ref{eq-Model}) around one valley. The other valley is connected to this one by time-reversal symmetry. (b) Calculated phonon-drag (solid lines) and eBCD (dashed lines) NANE coefficients as a function of temperature at $\mu = -75$ meV. (c) The ratio $\alpha^{\text{g}}_{zx}/\alpha^{\text{d}}_{zx}$ as a function of chemical potential and temperature. (d) Phonon-drag NANE at $\mu = -75$ meV for different phonon speed $c_\text{p}$.
    The eBCD contribution (dashed curve) is also plotted for comparison. In the calculation, we take $t=0.5v_D$, $m=50$ meV, $\tau_{\text{e}}=0.1$~ps, $L=5$~$\mu$m, $A_\sigma=5\times10^{7}$~$\rm\AA^2s^{-1}K^{-3}$; $c_{\mathrm{p}}= 1\times10^4$ m/s for (b); and $v_{D}=10^5$ m/s for (d).}
    \label{fig1}
\end{figure}

\emph{\color{blue}A model study.}
We illustrate the features of phonon-drag NANE using a 2D Dirac model. Consider two Dirac valleys (labeled by $\tau=\pm$) linked by $\mathcal T$ (and mirror ${M}_x$) symmetry, described by the Hamiltonian
\begin{eqnarray}
   \mathcal H_\tau= \tau t k_x +v_D(\tau k_x \sigma_x+k_y \sigma_y) + m \sigma_z,
    \label{eq-Model}
\end{eqnarray}
where   $\sigma$'s are Pauli matrices, $t$, $v_D$ and $m$ are real model parameters.
The first term is an energy tilt, and the last term opens a gap of $2|m|$.
The spectrum around one valley is shown in Fig.~\ref{fig1}(a).

For phonons, we consider acoustic phonons described by the Debye model. And their coupling to electrons is taken to be
the deformation potential coupling (details in \cite{supp}).
The phonon relaxation is approximated by $\tau_\text{p}^{-1} =  \tau_\text{B}^{-1} + \tau_\text{pp}^{-1}$~\cite{herring1954phonons}, containing boundary scattering and phonon-phonon scattering.
The phonon-phonon scattering is modeled as $\tau_\text{pp}^{-1}=A_\sigma q^2 T^3$ for mode $(\sigma\bm q)$~\cite{callaway1959,bao2010}, where $A_\sigma$ is an interaction constant.

The ${M}_x$ symmetry of the model permits nonzero $\alpha^\text{g}_{zx}$ and $\alpha^\text{d}_{zx}$, which are calculated numerically and shown in Fig.~\ref{fig1}(b) as a function of temperature, for two different values of parameter $v_D=10^6$ m/s and
$v_D= 10^5\,\text{m/s}$. While the eBCD contribution is insensitive to temperature, the phonon-drag contribution indeed displays a non-monotonic behavior, tending to vanish at both zero and high temperatures and exhibiting a pronounced peak in-between.
For smaller $v_D$ (which lowers the Fermi velocity), the eBCD contribution is weakened, whereas the phonon-drag NANE is significantly enhanced.
For $v_D= 10^5\,\text{m/s}$, the phonon-drag contribution dominates over eBCD with ${\alpha^{\text{g}}}/{\alpha^{\text{d}}}\sim 25$ at its peak value. These observations are consistent with our theoretical analysis above.

In Fig.~\ref{fig1}(c), we plot the ratio $\alpha^{\text{g}}_{zx}/\alpha^{\text{d}}_{zx}$ as a function of both temperature and chemical potential $\mu$. One can clearly see the dominance of phonon-drag NANE for a range of temperatures near the band edges.
This can be understood, since $v_F$ is smaller near band edges, and intuitively, the lower the electron/hole carrier population, the easier they are dragged by the phonons.

Finally, Fig.~\ref{fig1}(d) shows the phonon-drag NANE for different values of phonon velocity $c_\text{p}$.
One observes that with decreasing $c_\text{p}$, the peak gets more enhanced, confirming our analysis below Eq.~(\ref{RR}).
In addition, the peak position is shifted towards lower temperature. This can explained by noticing that
decreasing $c_\text{p}$ lowers the acoustic phonon energy and also the boundary scattering rate $\tau_\text{B}^{-1}\sim c_\text{p}/L$, such that phonon-phonon scattering can take over at a lower temperature, pushing the peak left along the $T$ axis.

\begin{figure}[t]
    \centering
    \includegraphics[width=1.0\linewidth]{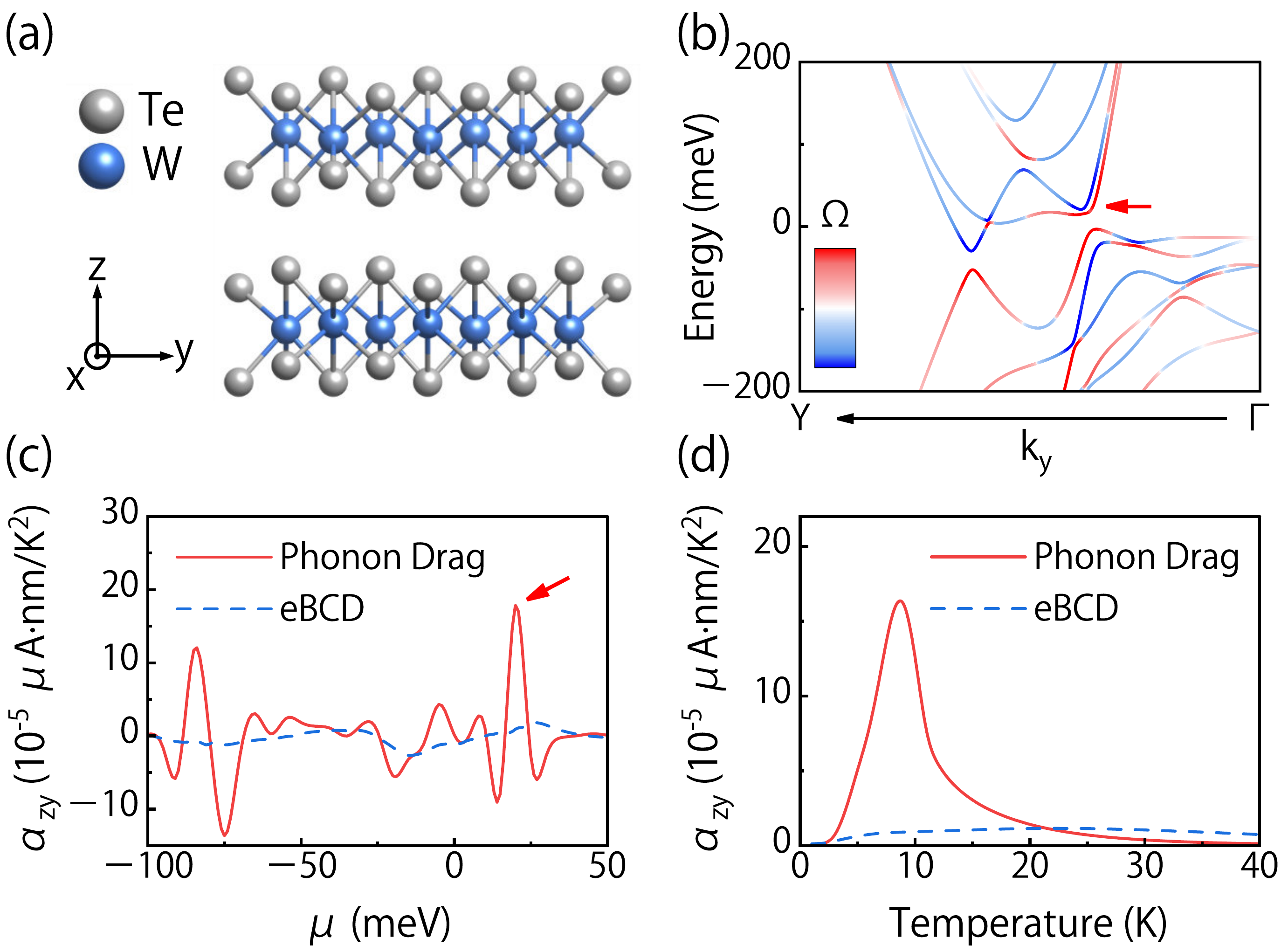}
    \caption{(a) Side view of crystal structure of bilayer T$_d$-WTe$_2$. (b) Calculated band structure along the high-symmetry path $\rm Y$-$\Gamma$. The color map show the distribution of Berry curvature $\Omega_z$. (c) Phonon-drag and eBCD contributions to NANE versus chemical potential, calculated at $10$ K. (d) Temperature dependence of the two contributions at $\mu=20$ meV (position indicated by arrows in (b) and (c)). }
    \label{fig2}
\end{figure}

\emph{\color{blue}Application to bilayer WTe$_2$.}
Next, we apply our theory to a concrete material example, bilayer T$_d$-WTe$_2$. Its low-symmetry structure (Fig.~\ref{fig2}(a)), having point group $C_s$ with a single mirror ${M}_y$, permits a nonlinear anomalous Hall effect from Berry curvature dipole~\cite{sodemann2015,du2018}, which has been detected in previous experiment~\cite{ma2019}. The crystal symmetry dictates that there is only one independent NANE coefficient $\alpha_{zy}$, which is our focus here.

Using first-principles calculations, we compute its band structure (calculation details in Ref.~\cite{supp}). The result is plotted in Fig.~\ref{fig2}(b), which agrees with previous studies~\cite{du2018,ma2019}. The phonon dispersion and relaxation of this system have been computed in
Ref.~\cite{wu2020}, which we adopt in our calculation here. As for electron-phonon coupling, since we are interested in low temperature range (below a few tens of Kelvin), we include only the deformation potential with acoustic phonons~\cite{supp}.
Evidently, this treatment underestimates the phonon drag, so our result should be regarded as a lower bound.

The calculated phonon-drag NANE (along with eBCD contribution) as a function of chemical potential at $T=10$~K is plotted in Fig.~\ref{fig2}(c). One can see the phonon-drag NANE exhibits multiple peaks, and it dominates over the eBCD contribution
for a large range. For example, at slight electron doping $\mu\sim 20$ meV, the phonon-drag contribution is about $19$ times larger than the eBCD contribution. This enhancement of phonon drag effect can be attributed to the relatively flat bands with sizable Berry curvature, as indicated in Fig.~\ref{fig2}(b).
At this chemical potential, we also plot the temperature dependence of $\alpha_{zy}^{\text{g}}$ and $\alpha_{zy}^{\text{d}}$ in Fig.~\ref{fig2}(d). The result again confirms our predicted peak feature of phonon-drag NANE, with the peak position at $\sim 10$ K.

Taking the estimated magnitude $\alpha^{\rm g}_{zy}\sim 1.5\times10^{-4}\,\mu\mathrm{A\,nm\,K^{-2}}$ at $10$ K
from Fig.~\ref{fig2}(d), under an applied temperature gradient of $1\,\mathrm{K}/\mu\mathrm{m}$~\cite{xu2019large,nakagawa2026observation} and with a sheet resistivity $\sim 700$~k$\Omega$~\cite{wang2015tuning}, the transverse voltage produced by this phonon-drag NANE for a sample with size of $3$~$\mu\mathrm{m}$ is $\sim 0.3$~$\mu$V, which can be readily detected in experiment.

\emph{\color{blue}Discussion.}
We have proposed a new physical effect --- phonon-drag NANE, which is fascinating as it combines the electron-phonon interaction and the electrons' quantum geometric property into a thermoelectric response.
This mechanism has no counterpart in nonlinear anomalous Hall effect, so it offers a case that violates the nonlinear Mott relation.
We establish a nice theoretical description of this effect in a single quantity of PD-BCD, which is a property of the coupled electron-phonon system.
The model study and real-material example demonstrate that phonon-drag NANE can far surpass the previously studied
eBCD contribution at low temperatures. This could be useful for thermoelectric applications at cryogenic temperatures, such as those needed for quantum computing and for deep space operations.

Our theory indicates that phonon-drag NANE is enhanced by slower $v_F$. Hence, besides WTe$_2$ studied there, semiconductors and semimetals having relatively flat low-energy bands could be suitable for generating a large phonon-drag NANE. Particularly,
moir\'e-engineered flat bands are commonly seen in twisted 2D materials~\cite{adak2024tunable,du2024nonlinear}, which may offer good candidates.

In this work, we focused on the phonon drag contribution to NANE via coupling with Berry curvature. We note that there are other possible mechanisms where phonon drag may play a role. For example, there could in principle exist contributions from the cooperative action of phonon drag and extrinsic electron scattering processes like side jump and skew scattering, which are interesting topics to explore in future studies.

Finally, our theory can be extended to other quasiparticles that can couple and drag electrons. For instance, in magnets, the off-equilibrium magnons may also drag electrons and produce NANE as well as other nonlinear responses. This will open a new playground of exploring nonlinear effects for coupled quasiparticle systems.

\bibliography{ref.bib}
\end{document}